\documentclass[aps,longbibliography,twocolumn,superscriptaddress,groupedaddress]{revtex4-2}
\usepackage{amssymb} \usepackage{color,graphicx} \usepackage{amsmath}
\usepackage{amsbsy} \usepackage{amsthm} \usepackage{bbm}
\usepackage{bm,bbm} \usepackage{float} \usepackage{braket}
\usepackage{placeins}
\usepackage[colorlinks=true,citecolor=blue,linkcolor=red,urlcolor=red]{hyperref}
\usepackage{comment}
\usepackage{mathtools}

\usepackage{ragged2e}
\usepackage{amssymb}
\usepackage{amsmath}
\usepackage{color,graphicx}
\usepackage{caption}
\usepackage{times}
\usepackage{amssymb}
\usepackage{amsmath}
\usepackage{amsthm}
\usepackage{mathrsfs}
\usepackage{mathtools}
\usepackage{caption}
\usepackage{times}
\usepackage{float}
\usepackage[colorinlistoftodos]{todonotes}
\usepackage{marginnote}
\usepackage[normalem]{ulem}
\usepackage{mathtools}
\usepackage{amsthm}
\usepackage{tabularx}
\usepackage{comment}
\usepackage{ragged2e}

\usepackage{hyperref}
\hypersetup{
 colorlinks=true,
 citecolor=red,
 linkcolor=blue,
 urlcolor=blue,
 pdfpagemode=UseNone,
 pdfstartview=FitH}

\newcommand{\bq}{\begin{equation}} \newcommand{\eq}{\end{equation}}
\newcommand{\bqali}{\begin{equation}\begin{aligned}}
\newcommand{\eqali}{\end{aligned}\end{equation}}

\newcommand\z{{\bf z}}

\newcommand\x{{\bf x}}
\newcommand\vv{{\bf v}}
\providecommand{\jj}{\mathbf{j}}
\newcommand\y{{\bf y}}

\graphicspath{{../Figures/}}

\newcommand{\dd}{\text{d}}
\newcommand{\xtilde}{{\raise.17ex\hbox{$\scriptstyle\sim$}}}

\providecommand{\norm}[1]{\lVert#1\rVert}
\providecommand{\ket}[1]{\lvert #1 \rangle}
\providecommand{\ave}[1]{\langle  #1 \rangle}
\providecommand{\bra}[1]{\langle #1 \lvert}
\begin{document}

\author{José Luis Gaona-Reyes}
\affiliation{Quantum Machines Unit, Okinawa Institute of Science and Technology
Graduate University, Onna, 904-0495, Okinawa, Japan.}

\author{Jason Twamley}
\affiliation{Quantum Machines Unit, Okinawa Institute of Science and Technology
Graduate University, Onna, 904-0495, Okinawa, Japan.}
\email{jason.twamley@oist.jp}

\title{Modifications in Bose-Einstein condensates analogue spacetime due to Gaussian continuous quantum measurements and Markovian feedback}

\date{\today}
\begin{abstract}
We study the modifications in the structure of the Bose-Einstein condensates analogue spacetime due to the incorporation of Gaussian continuous quantum measurements and Markovian feedback. By constructing a suitable family of unravelings which reproduces the Wiseman-Milburn feedback master equation, we obtain the corrections to the density and the phase of the wave function defining the dynamical evolution of the analogue spacetime metric. We show that for each realization of the stochastic process, the phase fluctuation satisfies a generalized Klein-Gordon equation, where the metric is now stochastic. In the limit of small continuous measurement and feedback strengths, we recover a massless Klein-Gordon equation, as in the standard case.
\end{abstract}
\maketitle

\section{Introduction}

When performing a measurement, there is an interaction between the system of interest and the measuring device. Moreover, the information of the system obtained through the measurement is not instantaneously retrieved, and one may wonder what is the effect of the measurement on the system when the time that the measurement takes is not negligible. This is the notion of a continuous quantum measurement \cite{Wiseman1993,Jacobs2006,Wiseman2011}, where a monitoring of the system is done without interruption. The state of the quantum system, determined by the observed measurement outcome, experiences a random evolution \cite{Mohamed2026}, resulting in the construction of stochastic Schrödinger equations (SSEs) to describe the evolution of the wave function of the system \cite{Albarelli2024}. One of the main applications of continuous quantum measurements is in feedback control protocols \cite{Jacobs2006}, where the information obtained by monitoring the system is used to modify the system Hamiltonian, while the measurement proceeds. In particular, the Wiseman-Milburn master equation \cite{Wiseman1993,Wiseman2011} is obtained after setting the feedback Hamiltonian proportional to the measurement record. This choice allows to obtain a Markovian master equation ---hence the name Markovian feedback--- which allows a simpler analysis when compared to other feedback protocols \cite{Jacobs2014}. 

Other areas of application of continuous quantum measurements  (see references in \cite{Jacobs2006,Mohamed2026}) include quantum metrology, for the development of protocols to surpass the conventional shot-noise magnetometry limit \cite{Geremia2003}; quantum information and computing, in order to increase the rate at which the information regarding initial state preparation is obtained \cite{Jacobs2006b}, or protecting unknown quantum states from decoherence \cite{Ahn2002}, by incorporating in both cases quantum feedback control; in quantum thermodynamics, linear feedback control techniques have been explored as a means of powering a qubit charger coupled to a quantised battery \cite{Mitchison2021}. Moreover, there is a growing interest \cite{Albarelli2024} in the interplay of measurement-based feedback with Machine Learning techniques \cite{Borah2021}. In foundations of quantum mechanics, continuous measurements have been considered for the understanding of the quantum-to-classical transition, by identifying whether environmental interaction is successful in inducing this transition \cite{Habib2002}. Moreover, we comment that some of the more robust dynamical collapse models \cite{Diosi1987,Pearle1989,Ghirardi1990,Bassi2003,Bassi2013,Tilloy2016}, which were historically introduced as a phenomenological alternative theory with respect to quantum mechanics, and for which there is active interest in constraining the corresponding parameter-spaces of the models \cite{Carlesso2022}, are formally equivalent to Gaussian continuous measurements \cite{Diosi2015}.

Continuous measurements and feedback control protocols in Bose-Einstein condensates (BECs) have also been considered \cite{Corney1997,Dalvit2002,Szigeti2009,Szigeti2010,Hiller2012}. A continuous monitoring in BECs can be achieved using phase contrast or interference imaging techniques \cite{Dalvitb2002}. The implementation of feedback control schemes in BECs may be motivated to overcome heating effects of the measurement backaction \cite{Hush2013}, or aiming at achieving multi-mode ground-state cooling in BEC systems \cite{Mehdi2025}. In this work, we are interested in the incorporation of Gaussian continuous measurements and Markovian feedback in BECs, as the latter are one of the scenarios in which analogue gravity \cite{Barcelo2011} has been developed (representative works for BEC-analogue gravity include  \cite{Garay2000,Barcelo2001,Leonhardt2003,Schutzhold2006,Carusotto2008,Retzker2008,Lahav2010,Jaskula2012,Steinhauer2014,Steinhauer2016,Eckel2018,Hu2019,Munoz2019,Kolobov2021,Fabbri2021,Viermann2022,Butera2023}). 

The idea behind analogue gravity is to reproduce, with systems which can be controlled in a laboratory, phenomena whose mathematical description is formally equivalent to that of the general (or special) relativistic case. The features of general relativity that are usually considered in analogue gravity are the kinematic ones, which aim at defining fields on curved spacetime by constructing effective metrics that mimic curved spacetime \cite{Barcelo2011}. Analogue gravity originated from the unlikeliness (due to the weakness of gravity with respect to other forces) of the verification of phenomena predicted by quantum field theory in curved spacetime through the observation of our Universe.
In addition to BECs, other systems considered within analogue gravity include optical fibers \cite{Philbin2008,Procopio2026}, water channel flows \cite{Rousseaux2008,Euve2016}, microcavity polaritons \cite{Nguyen2015}, among many others (see Ref. \cite{Barcelo2011,Almeida2023} for more details on each system). This research program has continued by aiming at analyzing specific geometries or specific cosmological scenarios. Even the possibility of predicting new effects of quantum field theory is not excluded \cite{Almeida2023}.

In this work, we consider the inclusion of the effects of Gaussian continuous quantum measurements and Markovian feedback in the construction of the effective metric in BECs analogue spacetime, as it allows to describe in a more faithful way the actual monitoring of the system and the extraction of information through a signal, as is done in laboratory experiments. Moreover, due to the formal equivalence between dynamical collapse models and continuous measurements, BECs analogue gravity could potentially become an arena to test collapse models, strengthening the use of BECs for this purpose \cite{Schrinski2023}.  In order to include these effects, we make use of a convenient way of writing the corresponding contribution to the total dynamics of the wave function, by choosing an appropriate unraveling for the density operator of the system, as discussed in Section~\ref{contmeasHam}. With this idea in mind, we revisit in Section \ref{contmeasag} the derivation of the analogue spacetime metric. Moreover, we show that in the limit of small strengths of the Gaussian quantum continuous measurement and of the Markovian feedback couplings, one can recover the analogy of the quantum fluctuations evolving in a spacetime metric, through an appropriate redefinition of the latter, which is the main result of our work, and which holds for each realization of the stochastic process. The fact that we recover the standard analogue gravity structure of spacetime in this limit is expected, as physically, the small strengths for the continuous measurement and feedback couplings imply that the system is only slightly disturbed by the extraction of information due to the measurement, and hence, the behavior of the system should not deviate from the case of no extraction of information, for which we know that the BECs analogue spacetime metric is well-defined.

Finally, in Section \ref{contmeasdens}, we discuss a particular case of our formalism, in which the operator driving the continuous measurement is the field (mass) density, which is also present in the original nonlinear Schrödinger equation leading to the emergence of the analogue spacetime structure.

\section{Linear unraveling for Continuous quantum measurement and Markovian feedback} \label{contmeasHam}

In this section, we review the basic notions \cite{Jacobs2006, Wiseman2011} behind the construction of a linear unraveling for the wave function $\ket{\psi_t}$ in order to encode a Gaussian continuous quantum measurement of the observable $\hat{L}(\x)$ defined at each point $\x$ in space, and Markovian feedback driven by the operator $\hat{F}(\x)$. 

In order to derive the evolution the wave function, there are two main elements that define the dynamics of the system. The first one is the measurement record of the observable $\hat{L}(\x)$ from which one can construct the evolution due to the continuous measurement \cite{Jacobs2006}. The measurement record $\dd L(\x)$ reads 
\begin{equation} \label{measrec}
\dd L(\x)=\ave{\hat{L}(\x)}_t \dd t + \frac{1}{2 \lambda}\int \dd \y D^{-1}(\x,\y)\xi_t(\y)\dd t,
\end{equation}
where $\ave{\hat{L}(\x)}_t=\bra{\psi_t}\hat{L}(\x)\ket{\psi_t}$, $\lambda$ is a coupling parameter encoding the strength of the measurement, and $\xi_t(\y)$ is a Gaussian noise satisfying  
\begin{equation} \label{Itonoise}
\mathbb{E}[\xi_t(\x)]=0, \quad \mathbb{E}[\xi_t(\x)\xi_{t'}(\y)]= D(\x,\y) \delta(t-t'),  
\end{equation}
with $\mathbb{E}[\cdot]$ denoting the stochastic average over all realizations. Here,  $D(\x,\y)$ denotes the spatial correlation kernel,  which we assume to satisfy $D(\x,\y)=D(\y,\x)$. Its inverse, $D^{-1}(\x,\y)$, satisfies $(D \circ D^{-1})(\x,\y)=\delta(\x-\y)$, where $\delta(\x-\y)$ is a Dirac delta correlation, and $\circ$ denotes the convolution of the kernels \footnote{For two kernels $D_1(\x,\y)$ and $D_2(\x,\y)$, their convolution $(D_1 \circ D_2)(\x,\y)$ reads $(D_1 \circ D_2)(\x,\y)=\int \dd \z D_1(\x,\z)D_2(\z,\y)$.}. 

The second element defining the evolution of the wave function is the feedback Hamiltonian $\hat{H}_\text{fb}$, driven by the observable $\hat{F}(\x)$. Without loss of generality, we introduce a coupling constant $\gamma$ such that 
\begin{equation} \label{fbham}
\hat{H}_\text{fb}= \hbar \gamma \int \dd \x \hat{F}(\x) \frac{\dd L(\x)}{\dd t}.    
\end{equation}
From Eqs.~\eqref{measrec} and \eqref{fbham}, one can show (see Appendix \ref{AppCMFB}), that in the Itô formalism \cite{Jacobs2010}, the evolution of the wave function is given by
\begin{equation} \label{wavefuncmfb}
\begin{split}
\dd \ket{\psi_t}&=\left(-\frac{\lambda^2}{2}\int \dd \x \dd \y D(\x,\y) \hat{L}_N(\x) \hat{L}_N (\y)\dd t \right.\\
&\left.+ \lambda \int \dd \x \hat{L}_N(\x) \xi_t(\x)\dd t-i \gamma \int \dd \x  \hat{F}(\x) \dd L(\x) \right.\\
&\left.-\frac{i\gamma}{2}  \int \dd \x \hat{F}(\x) \hat{L}_N(\x) \dd t \right.\\
&\left.-\frac{\gamma^2}{8 \lambda^2} \int \dd \x \dd \y D^{-1}(\x,\y)\hat{F}(\x)\hat{F}(\y)\dd t 
\right)\ket{\psi_t},
\end{split}
\end{equation}
where $\hat{L}_N(\z)=\hat{L}(\z)-\ave{\hat{L}(\z)}_t$ ($\z=\x,\y$). This leads to the following dynamical evolution for the conditional density operator $\hat{\varrho}_c=\ket{\psi_t}\bra{\psi_t}$
\begin{equation}
\begin{split}
&\frac{\dd \hat{\varrho}_c}{\dd t}\!=- \frac{i\gamma}{2} \int \dd \x [\hat{F}(\x),\{\hat{L}(\x),\hat{\varrho}_c \}]\\
&+\!\lambda^2\!\! \int \!\! \dd \x \dd \y D(\x,\y)\!\! \left(\hat{L}(\x) \hat{\varrho}_c \hat{L}(\y)\!\!-\!\!\frac{1}{2}\{\hat{L}(\x)\hat{L}(\y),\hat{\varrho}_c \}\right)\\
&+\frac{\gamma^2}{4 \lambda^2} \!\! \int \!\! \dd \x \dd \y D^{-1}\!(\x,\y)\!\! \left(\!\hat{F}(\x) \hat{\varrho}_c \hat{F}(\y)\!\!-\!\!\frac{1}{2}\{\hat{F}(\x)\hat{F}(\y),\hat{\varrho}_c  \}\! \right)\!\!\\
&+\lambda \int \dd \x \{\hat{L}_N(\x),\hat{\varrho}_c \}\xi_t(\x)\\
&- \frac{i \gamma}{2 \lambda} \int \dd \x \dd \y D^{-1}(\x,\y)[\hat{F}(\x),\hat{\varrho}_c]\xi_t(\y).
\end{split}
\end{equation}
Thus, when we average over all realizations, the density operator $\hat{\varrho}=\mathbb{E}[\hat{\varrho}_c]$ satisfies the Wiseman-Milburn feedback master equation \cite{Wiseman2011,Jacobs2014} 
\begin{equation} \label{mastereq}
\begin{split}
&\frac{\dd \hat{\varrho}}{\dd t}=-\frac{i\gamma}{2} \int \dd \x [\hat{F}(\x),\{\hat{L}(\x),\hat{\varrho}\}]\\
&+\!\lambda^2\!\! \int \!\! \dd \x \dd \y D(\x,\y)\left(\hat{L}(\x) \hat{\varrho} \hat{L}(\y)-\frac{1}{2}\{\hat{L}(\x)\hat{L}(\y),\hat{\varrho} \}\right)\\
&+\frac{\gamma^2}{4 \lambda^2} \!\! \int \!\! \dd \x \dd \y D^{-1}(\x,\y)\!\! \left(\!\hat{F}(\x) \hat{\varrho} \hat{F}(\y)\!\!-\!\!\frac{1}{2}\{\hat{F}(\x)\hat{F}(\y),\hat{\varrho}  \}\! \right).\\
\end{split}
\end{equation}
Given that all physically accessible quantities can be obtained from the density operator, for computation purposes one can use any SSE which leads to the same evolution for $\hat{\varrho}$. This is the concept of unraveling (see \cite{Caiaffa2017,Gaona2025} and references within). Straightforward calculations show that one such family of unravelings is given by
\begin{equation}\label{unravelings} 
\begin{split}
\dd \ket{\psi_t}&=\left(-i \frac{\gamma}{2} \int \dd \x \hat{F}(\x)\hat{L}(\x) \dd t \right.\\
&\left.-\frac{\lambda^2}{2}\int \dd \x \dd \y D(\x,\y) \hat{L}(\x)\hat{L}(\y) \dd t \right.\\
&\left.-\frac{\gamma^2}{8 \lambda^2}\int \dd \x \dd \y D^{-1}(\x,\y) \hat{F}(\x)\hat{F}(\y) \dd t \right.\\
&\left.+ \varsigma \left( {\lambda} \int \dd \x \hat{L}(\x) \xi_t ({\x}) \dd t \right. \right.\\
&\left.\left.-i \frac{\gamma}{2 \lambda} \int \dd \x \dd \y D^{-1}(\x,\y)\hat{F}(\x) \xi_t(\y)\dd t \right)\right)\ket{\psi_t},  
\end{split}
\end{equation} 
where following the approach of Ref.~\cite{Adler2007}, we set $\varsigma$ to be a complex constant such that $|\varsigma|^2=1$. When averaging over all realizations, we recover the Wiseman-Milburn master equation \eqref{mastereq}, as required. The corresponding Stratonovich equation (for a pedagogical discussion of the relation between the Itô and Stratonovich formalisms, see \cite{Jacobs2010}) for Eq.~\eqref{unravelings} is 
\begin{equation} \label{Stratounrav}
\begin{split}
&\frac{\dd \ket{\psi_t}}{\dd t}\!=\!\left(
\!-\!\frac{\lambda^2}{2}(1+\varsigma^2)\!\int\!\dd \x \dd \y D(\x,\y)\hat{L}(\x)\hat{L}(\y) \right.\\
&-\frac{\gamma^2}{8 \lambda^2}(1 - \varsigma^2)\int \dd \x \dd \y D^{-1}(\x,\y) \hat{F}(\x)\hat{F}(\y)\\
&-i \frac{\gamma}{2} \int \dd \x \left( \left(1-\frac{1}{2}\varsigma^2 \right)\hat{F}(\x)\hat{L}(\x)-\frac{1}{2} \varsigma^2 \hat{L}(\x)\hat{F}(\x) \right)\\
&\left.+\varsigma \! \left(\!\!  \lambda \!\!\int \!\! \dd \x \hat{L}(\x) \xi_t(\x)\!-\!\frac{i\gamma}{2 \lambda} \!\! \int\!\! \dd \x \dd \y \!D^{-1}\!(\x,\y)\!\hat{F}(\x)\xi_t(\y)\!\! \right) \!\!\right)\!\ket{\psi_t}\!.
\end{split}
\end{equation}
Let us define 
\begin{equation} \label{Hamilts}
\begin{split}
\hat{H}_1&\!\!=\!i\hbar\! \left(\!\!\varsigma\!\! \int \!\! \dd \x \hat{L}(\x)\xi_t(\x)\!-\!\frac{\lambda}{2}(1\! +\! \varsigma^2)\!\!\!\int\! \!\dd \x \dd \y\! D(\x,\y)\! \hat{L}(\x)\!\hat{L}(\y)\!\! \right)\!,\\
\hat{H}_2&\!=\frac{\hbar}{2}\!\int \!\!\dd \x \! \left( \!\left(1\!-\!\frac{1}{2}\varsigma^2 \right)\!\hat{F}(\x)\hat{L}(\x)
\!-\!\frac{1}{2}\varsigma^2 \hat{L}(\x)\hat{F}(\x) \!\!\right),\\
\hat{H}_3&\!
=\!-i \hbar\! \! \int\! \! 
\dd \x \dd \y \! D^{-1}\!(\x,\y)\hat{F}(\x)\!\left(\!\!\frac{i \varsigma}{2}\xi_t(\y)\!+\!\frac{\gamma}{8 \lambda}(1\!-\!\varsigma^2)\hat{F}(\y)\! \!\right)\!.
\end{split}    
\end{equation}
Thus, we have that $\hat{H}_1$ encodes the dynamical evolution of the continuous measurement, in the sense that even if there is no feedback, it still modifies the dynamical evolution of the system. Both $\hat{H}_2$ and $\hat{H}_3$ encode the effects of the feedback on the dynamics. We notice that $\hat{H}_2$, which explicitly depends on both the continuous measurement ($\hat{L}$) and feedback ($\hat{F}$) operators, appears in the dynamics in Eq.~\eqref{Stratounrav} with a coupling proportional to $\gamma$. Finally, $\hat{H}_3$, which depends only on the feedback operator $\hat{F}$, couples to the dynamics of Eq.~\eqref{Stratounrav} through the rate $\gamma/\lambda$ of the feedback and continuous measurement strengths. 

With the above definitions, the Stratonovich stochastic differential equation for $\ket{\psi_t}$ can be rearranged into the following form
\begin{equation} \label{StoHam}
\frac{\dd \ket{\psi_t}}{\dd t}=-\frac{i}{\hbar}\left[\lambda \hat{H}_1 + \gamma  \hat{H}_2 + \frac{\gamma}{\lambda} \hat{H}_3 \right]  \ket{\psi_t},
\end{equation}
We see that the evolution is not unitary in general, as the Hamiltonians are not Hermitian. In this regard, non-Hermitian Hamiltonians in the characterization of Bose-Einstein condensates have been previously discussed in the literature \cite{Ruostekoski1997}.

We remark that by construction, the dynamical evolution of the density operator $\hat{\varrho}$ obtained through the unraveling in Eq.~\eqref{StoHam} is exactly the same as that of the Wiseman-Milburn feedback master equation \eqref{mastereq}, and thus, all quantities which are directly computed from the density operator, such as quantum expectation values, will yield exactly the same result for both unravelings. Therefore, we can use the dynamical evolution for the wave function in Eq.~\eqref{StoHam} to analyze the effects of a Gaussian continuous measurement and Markovian feedback on any system of interest, by keeping into account that conditional results (i.e., those obtained before taking the stochastic average) are unraveling-dependent, but that by taking the stochastic average, one should obtain results valid for any unraveling. In the rest of our work we will consider the Stratonovich formalism, in order to take advantage of the property of having an ordinary chain rule \cite{Jacobs2010}.

\section{Incorporation of Gaussian continuous measurements and Markovian feedback in BEC analogue-gravity } \label{contmeasag}

\subsection{Dynamical evolution of the bosonic field}

Our starting point is the Hamiltonian of a system of bosons trapped in a potential, and described by the field operators $\hat{\psi}(\x)$ and $\hat{\psi}^\dagger(\x)$. To this Hamiltonian, we add the effects due to the Gaussian continuous quantum measurement of an operator ${L}(\hat{\psi}(\x),\hat{\psi}^\dagger(\x))$, and Markovian feedback driven by the operator $\hat{F}(\hat{\psi}(\x),\hat{\psi}^\dagger(\x))$, as encoded in the stochastic evolution of Eq.~\eqref{StoHam}. Therefore, we have that the total (non-Hermitian) Hamiltonian of our system is 
\begin{equation} \label{Hamiltonian}
\begin{split}
\hat{H}&=\int \!\dd \x \, \hat{\psi}^\dagger(\x)\left[{K}(\x) + {V}(\x) + \frac{1}{2}U_0 \hat{\psi}^\dagger(\x)\hat{\psi}(\x)\right]\hat{\psi}(\x)\\
&+ \lambda \hat{H}_1 + \gamma \hat{H}_2 +  \frac{\gamma}{\lambda} \hat{H}_3,
\end{split}
\end{equation}
where ${K}(\x)$ is the kinetic energy term, ${V}(\x)$ contains all potential terms which do not explicitly depend on the fields themselves (which may include both a confining potential, and a chemical potential \cite{Kurita2009}), and $U_0$ is the coupling of the nonlinear term. The Hamiltonians $\hat{H}_j$ ($j=1,2,3$) are defined as in Eq.~\eqref{Hamilts}, and we remark that in general they depend on the field operators $\hat{\psi}(\x)$ and $\hat{\psi}^\dagger(\x)$. We comment that the incorporation of a continuous measurement (with a nonlinear unraveling) in the dynamics of the Bose-Einstein condensate was previously considered in Ref.~\cite{Dalvit2002}, at the level of the Gross-Pitaevskii equation.

Since the pioneer work of Unruh \cite{Unruh1981},  the derivation of the analogue metrics in different systems described by a nonlinear Schrödinger equation has been extensively discussed before for the case of Bose-Einstein condensates (see for example \cite{Garay2000,Jain2007,Kurita2009}). From the Hamiltonian in Eq.~\eqref{Hamiltonian}, the corresponding Heisenberg equation for $\hat{\psi}(\x,t)$ reads 
\begin{equation} \label{Heisenberg}
\begin{split}
i \hbar \partial_t \hat{\psi}(\x,t)&=[{K}(\x) + {V}(\x)+U_0 \hat{\psi}^\dagger(\x,t)\hat{\psi}(\x,t)]\hat{\psi}(\x,t)\\
&+\lambda \hat{\mathcal{C}}_1 + \gamma \hat{\mathcal{C}}_2  +\frac{ \gamma}{\lambda} \hat{\mathcal{C}}_3,
\end{split}
\end{equation}
where we have set
\begin{equation} \label{Heissto}
\hat{\mathcal{C}}_j=[\hat{\psi}(\x,t),\hat{H}_j], \qquad j=1,2,3.
\end{equation}
Now, we consider the decomposition of the field into a mean-value contribution $\Psi(\x,t)=\ave{\hat{\psi}(\x,t)}$ and a quantum fluctuation $\hat{\phi}(\x,t)$, so that we have 
\begin{equation} \label{fielddec}
\hat{\psi}(\x,t)=\Psi(\x,t)+\hat{\phi}(\x,t),
\end{equation}
where $\ave{\hat{\phi}(\x,t)}=0$. Within the analogue gravity context, the dynamical evolution of $\Psi(\x,t)$ encodes the evolution of the analogue metric $g$ under which the quantum fluctuations $\hat{\phi}(\x,t)$ and $\hat{\phi}^\dagger(\x,t)$ evolve. 

Without loss of generality, let us assume that 
\begin{equation}
\hat{\mathcal{C}}_j=\mathcal{C}_{0,j}(\Psi,\Psi^*)+\hat{\mathcal{C}}_{1,j}(\Psi,\Psi^*,\hat{\phi},\hat{\phi}^\dagger)+\mathcal{O}(\hat{\phi}^2).
\end{equation}
In the derivation of our modified Gross-Pitaevskii equation, we will follow the approach of Ref.~\cite{Balbinot2025}, and include the contributions of both the continuous measurement and the feedback. From Eq.~\eqref{Heisenberg}, the dynamical evolution of $\Psi$ is given by the backreaction equation, namely
\begin{equation} \label{backreaction}
\begin{split}
&i \hbar \partial_t \Psi\!=\!(K\!+\!V\!+\!U_0 |\Psi|^2\!+\!2 U_0 \widetilde{n})\Psi\!+\!U_0 \widetilde{m}\Psi^* \!+\! U_0 \ave{\hat{\phi}^\dagger \hat{\phi}^2} \\
&+\lambda (\mathcal{C}_{0,1}+\ave{\hat{\mathcal{C}}_{1,1}})+\gamma (\mathcal{C}_{0,2}+\ave{\hat{\mathcal{C}}_{1,2}})+\frac{\gamma}{\lambda}(\mathcal{C}_{0,3}+\ave{\hat{\mathcal{C}}_{1,3}}),
\end{split}
\end{equation}
with $\widetilde{n}=\ave{\hat{\phi}^\dagger \hat{\phi}}$ and $\widetilde{m}=\ave{\hat{\phi}^2}$ denoting the normal and anomalous averages, which depend only on the quantum fluctuations. From the decomposition in Eq.~\eqref{fielddec}, and the evolution for $\hat{\psi}$ and $\Psi$ in Eqs.~\eqref{Heisenberg} and \eqref{backreaction}, the quantum fluctuation $\hat{\phi}$ obeys
\begin{equation} \label{quantumopeq}
\begin{split}
&i \hbar \partial_t \hat{\phi}=(K+V+2U_0|\Psi|^2)\hat{\phi}+ U_0\Psi^2 \hat{\phi}^\dagger + 2 U_0 \Psi (\hat{\phi}^\dagger \hat{\phi}-\widetilde{n})\\
&+U_0 \Psi^*(\hat{\phi}^2-\widetilde{m})+U_0(\hat{\phi}^
\dagger \hat{\phi}^2-\ave{\hat{\phi}^\dagger \hat{\phi}^2})+\lambda(\hat{\mathcal{C}}_{1,1}-\ave{\hat{\mathcal{C}}_{1,1}})\\
&+ \gamma (\hat{\mathcal{C}}_{1,2}-\ave{\hat{\mathcal{C}}_{1,2}})+\frac{ \gamma}{\lambda}(\mathcal{C}_{1,3}-\ave{\mathcal{C}_{1,3}}).
\end{split}
\end{equation}
From the backreaction equation \eqref{backreaction}, in a first approximation we neglect the effects due to the quantum fields. Therefore, the evolution of the condensate wave function $\Psi$ reads
\begin{equation} \label{GPE}
\begin{split}
&i \hbar \partial_t \Psi\!=\!(K\!+\!V\!+\!U_0 |\Psi|^2\!)\Psi+\lambda \mathcal{C}_{0,1}+\gamma \mathcal{C}_{0,2}+\frac{\gamma}{\lambda}\mathcal{C}_{0,3}.
\end{split}
\end{equation}
This is our modified Gross-Pitaevskii (GP) equation, as it reduces to the well-known dynamical evolution for $\Psi$ for the case $\gamma=\lambda=0$.  As we will see below, the dynamical evolution of $\Psi$ given by Eq.~\eqref{GPE} is enough to construct the analogue spacetime metric. However, for completeness, we also write down the modified Bogoliubov-de Gennes (BdG) equation, which describes the dynamical evolution of $\hat{\phi}$, and that can be recovered from Eq.~\eqref{quantumopeq} by neglecting the second and third order terms, as well as all expectation values, obtaining
\begin{equation}
\begin{split}
i \hbar \partial_t \hat{\phi}=&(K+V+2U_0|\Psi|^2)\hat{\phi}+ U_0\Psi^2 \hat{\phi}^\dagger\\
&+\lambda \hat{\mathcal{C}}_{1,1}+ \gamma \hat{\mathcal{C}}_{1,2}+\frac{ \gamma}{\lambda}\mathcal{C}_{1,3}.
\end{split}
\end{equation}
where the condensate wave function $\Psi$ is assumed to satisfy the modified GP equation \eqref{GPE}. The standard BdG equation is recovered by setting $\gamma=\lambda=0$, as in the GP case. 
Before constructing the analogue spacetime metric, we remark that in contrast with works on quantum backreaction in Bose-Einstein condensates (see for example \cite{Schutzhold2005,Pal2024,Balbinot2025,Holanda2025}), where under the same approximations the standard GP and BdG equations are recovered, we see that this is not the case in our approach, as the system evolution includes additional Hamiltonian terms (second line in Eq.~\eqref{Hamiltonian}) encoding the continuous measurement and the feedback, and which are naturally not present in the standard case.

\subsection{Construction of the analogue spacetime metric}
Let us express $\Psi(\x,t)$ in the Madelung representation
\begin{equation} \label{Madelung}
\Psi(\x,t)=\sqrt{n(\x,t)}e^{i S(\x,t)}.   
\end{equation}
If we substitute $\Psi$ given by Eq.~\eqref{Madelung} in Eq.~\eqref{GPE}, and consider the evolution of the real and  imaginary parts, we obtain, respectively
\begin{equation}  \label{Bernoulli}
\begin{split}
&\hbar \partial_t S \!+\! n^{-1/2}K n^{1/2}\!+\!\frac{m}{2}v^2 \!+\!V \!+\!U_0 n\!+\! f_b(n,S;\lambda,\gamma)=0,
\end{split}
\end{equation}
and 
\begin{equation} \label{continuity}
\partial_t n  + \nabla \cdot (n \vv) =f_c(n,S;\lambda,\gamma),
\end{equation} 
where $\vv=\frac{\hbar}{m}\nabla S$ \cite{Jain2007,Kurita2009} and we have defined
\begin{equation}
f_b=n^{-1/2}\left(\lambda \mathcal{B}_{\text{R},1}+ \gamma \mathcal{B}_{\text{R},2}+ \frac{\gamma}{\lambda} \mathcal{B}_{\text{R},3}  \right), 
\end{equation}
\begin{equation}
f_c(n,S;\lambda,\gamma)=-\frac{2}{\hbar}n^{1/2}\left(\lambda \mathcal{B}_{\text{I},1}+ \gamma \mathcal{B}_{\text{I},2}+ \frac{\gamma}{\lambda} \mathcal{B}_{\text{I},3} \right),
\end{equation}
with
\begin{equation}
\begin{split}
\mathcal{B}_{\text{R},j}(n,S)&=\cos(S)\text{Re}[\mathcal{C}_{0,j}]+\sin(S)\text{Im}[\mathcal{C}_{0,j}],\\
\mathcal{B}_{\text{I},j}(n,S)&=\sin(S)\text{Re}[\mathcal{C}_{0,j}]-\cos(S)\text{Im}[\mathcal{C}_{0,j}].
\end{split}    
\end{equation}
Thus, the standard Bernoulli and continuity equations for the background density $\rho=n$ and current $\jj=n \vv$ \cite{Kurita2009} are recovered in the limit $\gamma=0, \lambda=0$ (in that order, as the feedback depends on the measurement record) from Eqs.~\eqref{Bernoulli} and \eqref{continuity}.

In order to construct the analogue spacetime metric, let us adapt the approach of Ref.~\cite{Pal2024} to the scenario discussed in this work, by considering the evolution of the fluctuations of the density $n$ and the phase $S$
\begin{equation} \label{seriesexp}
n=n_0 + n_1, \qquad S=S_0+S_1,   
\end{equation}
where it is assumed that the background $(n_0,S_0)$ satisfies Eqs.~\eqref{Bernoulli} and ~\eqref{continuity}. This background is not the same as that of the number-conserving approach considered Ref.~\cite{Pal2024}, where the corresponding background density and phase include perturbations in these quantities. This is not the case in the present work. In addition, in Ref.~\cite{Pal2024} there is a dynamical particle exchange between the condensate and the excitation, which is also not present in this work. However, the modifications to the dynamics given by the continuous measurement and feedback effectively play an equivalent role. With these considerations in mind, we can nevertheless use the results of Ref.~\cite{Pal2024} to derive the dynamical evolution of the phase perturbation $S_1$. 
Indeed, direct substitution of Eq.~\eqref{seriesexp} in Eqs.~\eqref{Bernoulli} and \eqref{continuity} yields the dynamical evolution of the fluctuations
\begin{equation} \label{Berfluc}
\hbar \partial_t S_1 + U_0 n_1 + \hbar \vv_0 \cdot \nabla S_1 + \dot{f}_b n_1 + f_b' S_1=0,    
\end{equation}
\begin{equation} \label{contfluc}
\partial_t n_1 + \frac{\hbar}{m}\nabla \cdot (n_0 \nabla S_1)+ \nabla \cdot (n_1 \vv_0)=\dot{f}_c n_1 + f_c'S_1 ,
\end{equation}
where the dots and the primes in $f_c,f_b$ denote partial derivatives with respect to $n$ and $S$, respectively, evaluated at the background $(n_0,S_0)$. Working in the hydrodynamical approximation (as usually done in BEC analogue gravity), we have neglected any effects from the quantum potential term \cite{Barcelo2001} $n^{-1/2}K n^{1/2}$ in Eq.~\eqref{Bernoulli}. In addition, we have set $\vv_0=\frac{\hbar}{m}\nabla S_0$. From Eq.~\eqref{Berfluc}, we can obtain an expression for $n_1$ which, upon substitution on Eq.~\eqref{contfluc} yields 
\begin{equation} \label{S1dynev}
\begin{split}
&\partial_t\! \left(\!\frac{1}{\bar{U}_0}\!\left(\!\partial_t\!+\!\vv_0 \!\cdot\! \nabla \!+\! \frac{f_b'}{\hbar}\!\right)\!S_1\!\right)\! +\!\nabla\! \cdot\! \left(\!  \frac{\vv_0}{\bar{U}_0}\!\left(\!\partial_t\!+\!\vv_0\! \cdot\! \nabla\!+\!\frac{f_b'}{\hbar}\! \right)\!S_1 \! \!\right)\\
&-\!\nabla\! \cdot \!\left(\frac{n_0}{m}\nabla S_1 \right)-\frac{\dot{f}_c}{\bar{U}_0}\!\left(\!\partial_t + \vv_0 \cdot \nabla + \frac{f_3'}{\hbar}\!\right)\!S_1+\frac{f_c'}{\hbar}S_1=0,
\end{split}    
\end{equation}
with $\bar{U}_0=U_0 + \dot{f}_b$. Therefore, the dynamical evolution for $S_1$ can be written as \cite{Pal2024}
\begin{equation} \label{genKG}
\frac{1}{\sqrt{-g}}\mathcal{D}_\mu(\!\sqrt{-g}g^{\mu \nu}\mathcal{D}_\nu S_1\!)-g^{\mu \nu}\!\!\!\mathcal{A}_\nu \!\mathcal{D}_\nu S_1 - \mathcal{B}^\mu \mathcal{D}_\mu S_1 + \mathcal{M}^2 \!S_1\!\!=\!0,    
\end{equation}
with 
\begin{equation} \label{metric}
g_{\mu \nu}=\sqrt{\frac{n_0}{m \bar{U}_0}} \left(\begin{array}{cccc}-\left(\bar{U}_0\frac{n_0}{m}-v_0^2\right) & -v_{01} & -v_{02} &-v_{03}\\
-v_{01} & 1 & 0 & 0 \\
-v_{02} & 0 & 1 & 0\\
-v_{03} & 0 & 0 & 1 \end{array}\right).  
\end{equation}
Here, the vector fields $\mathcal{A}^\mu$ and $\mathcal{B}^\mu$ read 
\begin{equation} \label{vecfields}
\mathcal{A}^{\mu}=-\frac{f_b'}{\hbar \sqrt{-g} \bar{U}_0}(1,\vv_0),\quad \mathcal{B}^\mu=-\frac{\dot{f}_c}{\sqrt{-g}\bar{U}_0}(1,\vv_0),
\end{equation}
and the modified derivative operator is 
\begin{equation} \label{derivop}
\mathcal{D}_\mu=\partial_\mu + \mathcal{A}_\mu = \left(\frac{f_b'}{\hbar}+\partial_t,\nabla  \right),  
\end{equation}
whereas the ``mass" term reads 
\begin{equation} \label{massterm}
  \mathcal{M}^2=-\frac{1}{\hbar \sqrt{-g}}f_c'.   
\end{equation}
Thus, we see that the incorporation of the Gaussian continuous quantum measurement of the observable $\hat{L}$ and Markovian feedback driven by $\hat{F}$  lead to a generalized Klein-Gordon equation, where the spacetime metric itself (through $\dot{f}_b$ in $\bar{U}_0$) is modified, in addition to the appearance of vector fields $\mathcal{A}^\mu$ and $\mathcal{B}^\mu$, as well as the ``mass" term $\mathcal{M}^2$. Moreover, here we have a stochastic metric $g_{\mu \nu}$ rather than the deterministic case well-studied in the literature. This is the main result of this work, and it holds for each realization of the stochastic process. Moreover, as we did not specify any particular value of $\varsigma$ that completely specifies the unraveling, our results hold for all the unravelings in Eq.~\eqref{Stratounrav}. We expect that a similar result should hold for any unraveling of Eq.~\eqref{mastereq} which is linear in the wave function $\ket{\psi_t}$.

\subsubsection*{Small $\lambda,\gamma$-coupling limit}
For small values of $\lambda, \gamma$, satisfying $\gamma \ll \lambda \ll 1$, we can safely neglect the mass term $\mathcal{M}^2$ as well as the vector fields $\mathcal{A}^\mu$ and $\mathcal{B}^\mu$ in Eq.~\eqref{genKG}. In this limit, the dynamical evolution of $S_1$ is just that of a massless Klein-Gordon field, i.e.
\begin{equation} \label{KG}
 \frac{1}{\sqrt{-\text{det}g}}\partial_\mu [\sqrt{-\text{det}g}g^{\mu \nu}\partial_\nu S_1]=0, \qquad (\gamma \ll \lambda \ll 1).  
\end{equation}
The calculations of phenomena in quantum field theory in this analogue setting, such as the emission of analogue Hawking radiation, can be followed by using the results of previous works \cite{Jain2007,Kurita2009}, while keeping into account that we have not  included quantum backreaction effects, which would necessarily imply to keep all the terms in Eqs.~\eqref{backreaction} and \eqref{quantumopeq}. However, an important remark should be made. The incorporation of stochasticity alters the fact that information does not change from hypersurface to hypersurface \cite{Okon2014}. This would lead to a dependence on the choice of the hypersurface of the Klein-Gordon product between two functions, which is the essential ingredient in the estimation of analogue Hawking radiation emission. However, given that we are considering the limit  $\gamma \ll \lambda \ll 1$, one can argue that the effects of both the continuous measurement and the Markovian feedback can be regarded as a perturbation to the standard Hamiltonian from which the dynamical evolution for the bosonic field $\hat{\psi}(\x)$ is derived, and for which we know that the Klein-Gordon product in the analogue spacetime is independent of the choice of the hypersurface. 
 
In what follows, we provide an example for a particular choice of operator $\hat{L}$ driving the continuous measurement within the massless Klein-Gordon regime. 

\section{Continuous measurement of the field density} \label{contmeasdens}

Let us consider a Gaussian continuous quantum  measurement of the mass density of the field $\hat{\psi}(\x,t)$. Therefore, we set 
\begin{equation} \label{choice}
\hat{L}=m \hat{\psi}^\dagger (\x,t) \hat{\psi}(\x,t), \qquad \hat{F}=0.  
\end{equation}
For this choice of operator,  considered also in previous works \cite{Szigeti2009,Szigeti2010} \footnote{Indeed, it suffices to identify $D(\x-\y)=\int \dd \x' \Gamma(\x-\x')\Gamma(\x'-\y)$, where $\Gamma(\x-\y)$ is the resolution length scale of the measurement considered in Ref.~\cite{Szigeti2010}}, we also set $\varsigma=-i$. From Eqs.~\eqref{Stratounrav} and ~\eqref{StoHam}, we see that in this limit the evolution due to $\hat{H}_1$, a purely stochastic Hamiltonian, is unitary. This is the  well-known result of encoding a Gaussian continuous measurement through a unitary unraveling in the Stratonovich formalism \cite{Adler2007}. Direct substitution in Eq.~\eqref{Heissto} yields $\hat{\mathcal{C}}_1=\hbar m \hat{\psi}(\x,t) \xi_t(\x)$, which considerably simplifies the analysis. Indeed, we have that in this case 
\begin{equation}
\mathcal{B}_{\text{R},1}(n,S)=\hbar  m \sqrt{n(\x,t)}\xi_t(\x), \qquad \mathcal{B}_{\text{I},1}(n,S)=0.
\end{equation} 
Thus, for the background density $\rho$ and current $\jj$, only the Bernoulli equation \eqref{Bernoulli} acquires an explicit stochastic dependence, while the standard continuity equation \eqref{continuity} holds for each realization of the stochastic process. However, we remark that, being the solutions of this system of equations, both $n(\x,t)$ and $S(\x,t)$ [cf. Eq.~\eqref{Madelung}] will be stochastic quantities.  

For this choice of continuous measurement operator, one can show that the massless Klein-Gordon field equation \eqref{KG} holds for all values of $\lambda$ as $f_b$ does not depend on $(n,S)$ and $f_c=0$. Moreover, from the definition of $\bar{U}_0$ we have that $\bar{U}_0=U_0$, so the continuous measurement of $\hat{L}$ does not modify the coupling $U_0$, as one might have suspected due to the fact that the continuous monitoring operator matches the structure of the original nonlinearity in Eq.~\eqref{Hamiltonian}.

Already without the inclusion of the contribution due to the continuous measurement, analytical solutions of the dynamical equation for $\Psi(\x,t)$ are very limited, so that numerical analysis is often used to study the behavior the system. Assuming this solution is known, one can always treat the contribution to the Hamiltonian due to the continuous measurement as a perturbation, and solve to a desired degree of accuracy in $\lambda$. To illustrate this point, we have that the $l$-th order in $\lambda$ system of equations for $(\rho,\jj)$, or equivalently, for $(n,S)$ is given by
\begin{equation}
\begin{split}
&\hbar \partial_t S_l + K^{(l)} + V \delta_{l,0}+ \hbar m \xi_t(\x) \delta_{l,1}+ U_0 n_{l}\\
&+\frac{\hbar^2}{2m}\sum_{k=0}^l \nabla S_k \cdot \nabla S_{l-k}=0, 
\end{split}
\end{equation}
\begin{equation}
\partial_t n_{l}+ \sum_{k=0}^l \left(\nabla n_{k}S_{l-k} + n_{k} \nabla S_{l-k} \right) =0,
\end{equation}
where we are assuming
\begin{equation}
n(\x,t)=\sum_{k=0}^\infty \lambda^k n_{k}(\x,t), \qquad S(\x,t)=\sum_{k=0}^\infty \lambda^k S_k(\x,t), 
\end{equation}
and similarly $n^{-1/2}Kn^{1/2}=\sum_{j=0}^\infty \lambda^j K^{(j)}$. Notice that the zero-th order equations are just the standard Bernoulli and continuity equations, respectively, so the solution is deterministic. It is only at first order in $\lambda$ where the stochasticity is explicit in the system of equations.

Therefore, in order to qualitatively show the modifications due to the continuous measurement to the condensate wave function density $n$ and phase $S$, we solve the modified Gross-Pitaevskii equation numerically \footnote{See Supplemental Material at http://link.aps.org/supplemental/10.1103/8rf1-ktsb  for the code used in the simulations.}, and extract both quantities from $\Psi$. For simplicity, in what follows we restrict to a one-dimensional scenario. Assuming that the potential trapping the BEC is a harmonic one, with trapping frequency $\omega$, the corresponding modified Gross-Pitaevskii equation for the wave function condensate $\Psi$ reads
\begin{equation}
\begin{split}
i \hbar \partial_t \Psi(x,t)&=\left(-\frac{\hbar^2}{2m}\partial_{xx}+\frac{1}{2}m \omega^2 x^2 +U_0|\Psi(x,t)|^2 \right.\\
&\left. +\hbar \lambda m \xi_t(x)\!\right)\Psi(x,t). 
\end{split}
\end{equation}
Let us define the dimensionless quantities
\begin{equation}
y=\frac{x}{x_0} \qquad \tau=\omega t, \qquad \tilde{\Psi}(y,\tau)=x_0^{1/2}\Psi(x_0 y,\omega^{-1} \tau ),  
\end{equation}
with $x_0=\sqrt{\hbar/(m \omega)}$. Therefore, in units of $\hbar \omega$, we have 
\begin{equation} \label{dimlessGPE}
i \partial_\tau \tilde{\Psi}(y,\!\tau)\! \!=\!\! \left(\!-\!\frac{1}{2} \partial_{yy}\!+\!\frac{1}{2} y^2\!+\! \tilde{U}_0 |\tilde{\Psi}(y,\!\tau)|^2 \!+\! \tilde{\lambda}\tilde{\xi}_{\tau}(y)\!\!\right)\!\tilde{\Psi}(y,\!\tau),
\end{equation}
with the dimensionless nonlinear coupling given by $\tilde{U}_0=U_0/(x_0 \hbar \omega)$. If the correlation $D$ [cf. Eq.~\eqref{Itonoise}] has dimensions of $[x_0^k]$, then the continuous measurement strength $\lambda$ is rescaled as $\tilde{\lambda}=\lambda m \sqrt{x_0^k/\omega}$, and the noise as 
\begin{equation}
\tilde{\xi}_\tau(y)=\frac{1}{\sqrt{x_0^k \omega}}\xi_{\omega^{-1}\tau}(x_0y), 
\end{equation}
so that we keep a vanishing mean $\mathbb{E}[\tilde{\xi}_\tau(y)]=0$ and now the correlation reads
\begin{equation}
\mathbb{E}[\tilde{\xi}_\tau(y)\tilde{\xi}_{\tau'}(y')]=\tilde{D}(y,y')\delta(\tau-\tau'), 
\end{equation}
with $\tilde{D}(y,y')=x_0^{-k}D(x_0y,x_0y')$. Now, one can numerically solve Eq.~\eqref{dimlessGPE} using the split-step Fourier method, by using the fast Fourier transform, and calculate the dimensionless density $\tilde{n}(y,\tau)=|\tilde{\Psi}(y,\tau)|^2$ and the phase ${S}(y,\tau)=\text{Arg}[\tilde{\Psi}(y,\tau)]$.
In what follows, we fix the correlation function to be that of a 1D reduction of the Continuous Spontaneous Localization (CSL) dynamical collapse model \cite{Bassi2003,Bassi2013}. The CSL model is formally equivalent to a continuous measurement of the mass density of the system \cite{Diosi2015}. In the particular case of the CSL model, two phenomenological parameters are introduced: the collapse rate $\lambda_\text{CSL}$ and the correlation length $r_c$. One can show that for a BEC in a harmonic trap (see Appendix~\ref{CSLapp}), the correlation function $\tilde{D}(y,y')$ reads
\begin{equation}
\tilde{D}(y,y')=\frac{x_0^3}{4 \pi^{3/2} r_c (a_\perp^2+2r_c^2)} \exp \left(-\frac{x_0^2(y-y')^2}{4 r_c^2} \right),
\end{equation}
with $a_\perp=\sqrt{\hbar/(m \omega_\perp)}$ the oscillation length and $\omega_\perp$ the trapping frequency in the transverse direction. In addition, the dimensionless measurement strength $\tilde{\lambda}$ is given in terms of the phenomenological parameters of the CSL model as 
\begin{equation}
\tilde{\lambda}=\frac{m}{\sqrt{x_0^3 \omega}}\sqrt{\frac{\lambda_\text{CSL} (4 \pi r_c^2)^{3/2}}{m_0^2}},  
\end{equation}
with $m_0$ the reference nucleon mass assumed in the CSL model. The use of BECs to test the predictions of the CSL model has been previously considered in Ref.~\cite{Schrinski2023}.

\begin{figure}[!t]
\centering
\includegraphics[width=\columnwidth]{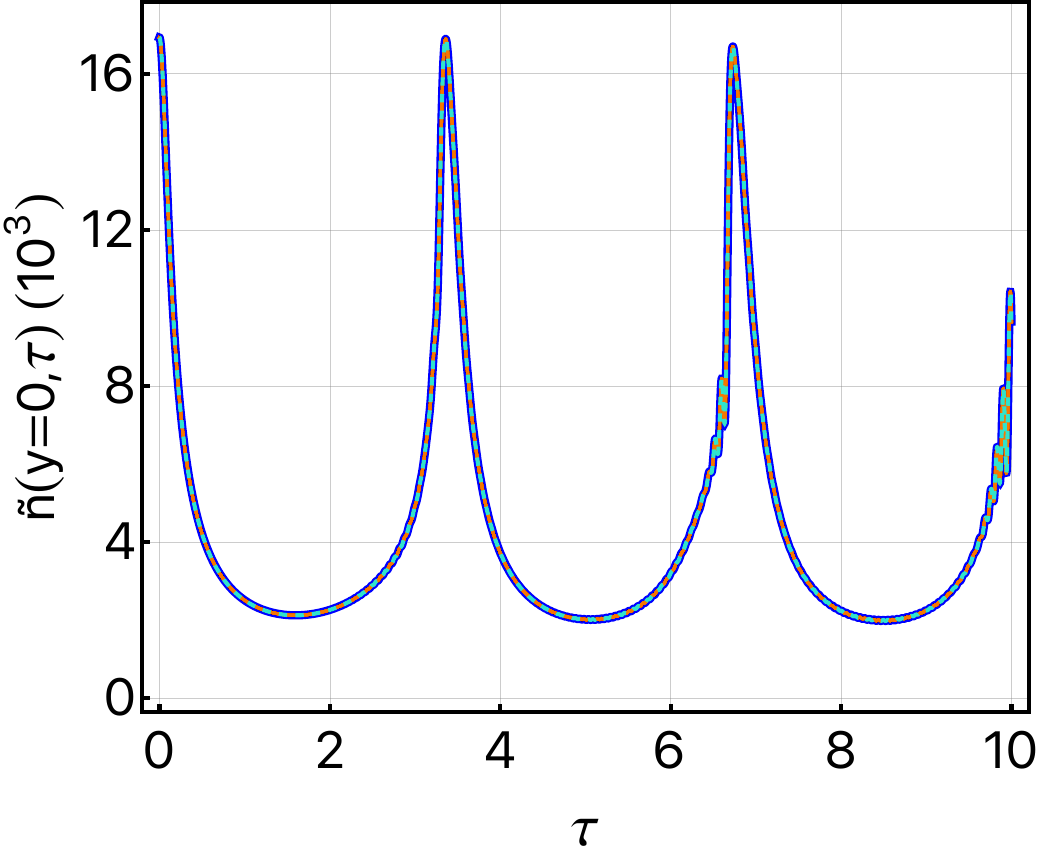}
\caption{\justifying 
Time evolution of the condensate dimensionless density $\tilde{n}(y=0,\tau)$ for 100 realizations (orange lines) of the noise. We also show the evolution of the stochastic average of $\tilde{n}(y=0,\tau)$ (cyan dashed line), and of the standard density without continuous measurement, $\tilde{n}(y=0,\tau;\lambda=0)$ (blue line).}
\label{fig1}
\end{figure}

For the dimensionless density $\tilde{n}(y,\tau)=|\tilde{\Psi}(y,\tau)|^2$, we show in Fig.~\ref{fig1} its evolution in time at a fixed position $y=0$.  Here and in the rest of the figures, we have considered our initial state to be a Gaussian state $\tilde{\Psi}(y)=\sqrt{N}/\pi^{1/4}\exp[-y^2/2]$, with $N$ the total number of atoms in the BEC. In addition, we have set $m=1.409 \times 10^{-25}$ kg, $\omega=2 \pi \times 7$ Hz, $\omega_\perp=2 \pi \times 70$ Hz, which correspond to a BEC of $N=3\times10^4$ $^{85}\text{Rb}$ atoms, as reported in Ref. \cite{Everitt2017}. 

\begin{figure}[!t]
\centering
\includegraphics[width=\columnwidth]{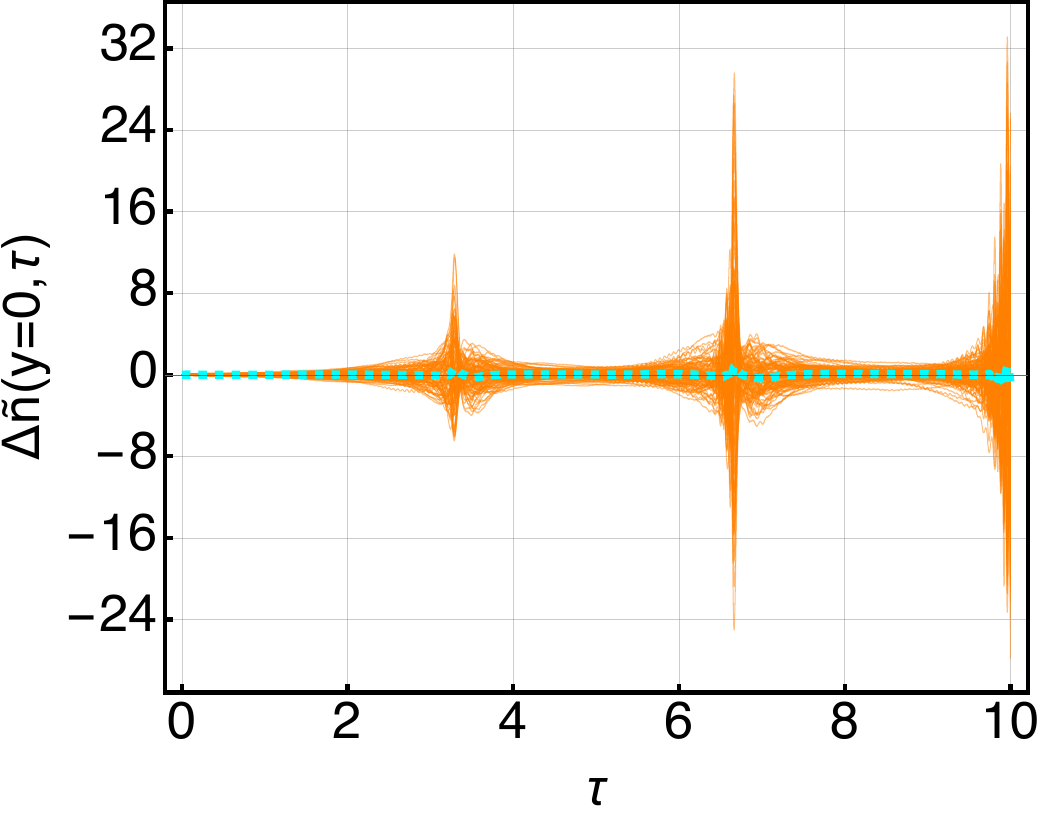}
\caption{\justifying Time evolution of the difference $\Delta \tilde{n}(y=0,\tau)=\tilde{n}(y=0,\tau)-\tilde{n}(y=0,\tau;\lambda=0)$ between the condensate density $\tilde{n}(y=0,\tau)$ for 100 realizations (orange lines) of the noise, and the standard condensate density without continuous measurement $(\lambda=0)$. The stochastic average of $\Delta \tilde{n}(y=0,\tau)$ is also shown (cyan dashed line).}
\label{fig2}
\end{figure}
In addition, our 1D effective nonlinear coupling term $U_0$ is given by \cite{Manju2018}
\begin{equation}
U_0=\frac{2^{5/2}}{3N}\frac{1}{\sqrt{m \omega^2}}\left[\frac{15N U_{0,\text{3D}}\omega_\perp^2 \omega \left(\frac{m}{2} \right)^{3/2}}{8 \pi} \right]^{3/5},
\end{equation}
where $U_{0,\text{3D}}=4 \pi \hbar^2 a_s/m$, with $a_s$ the scattering length. This yields  $U_0=5.063 \times 10^{-41}$ J$\cdot \text{m}$ for $a_s=5 a_0$ \cite{Everitt2017,Manju2018}, with $a_0$ being the Bohr radius. For illustrative purposes, we set $\lambda_\text{CSL}=10^{-14} \, \text{Hz}$ and $r_c=10^{-5} \, \text{m}$. To our knowledge, this choice has not yet  been discarded neither theoretically nor experimentally as a suitable set of values for the phenomenological parameters of the CSL model. For a recent exclusion plot of the CSL phenomenological parameters, see Ref.~\cite{Aprile2026}.

\begin{figure}[!t]
\centering
\includegraphics[width=\columnwidth]{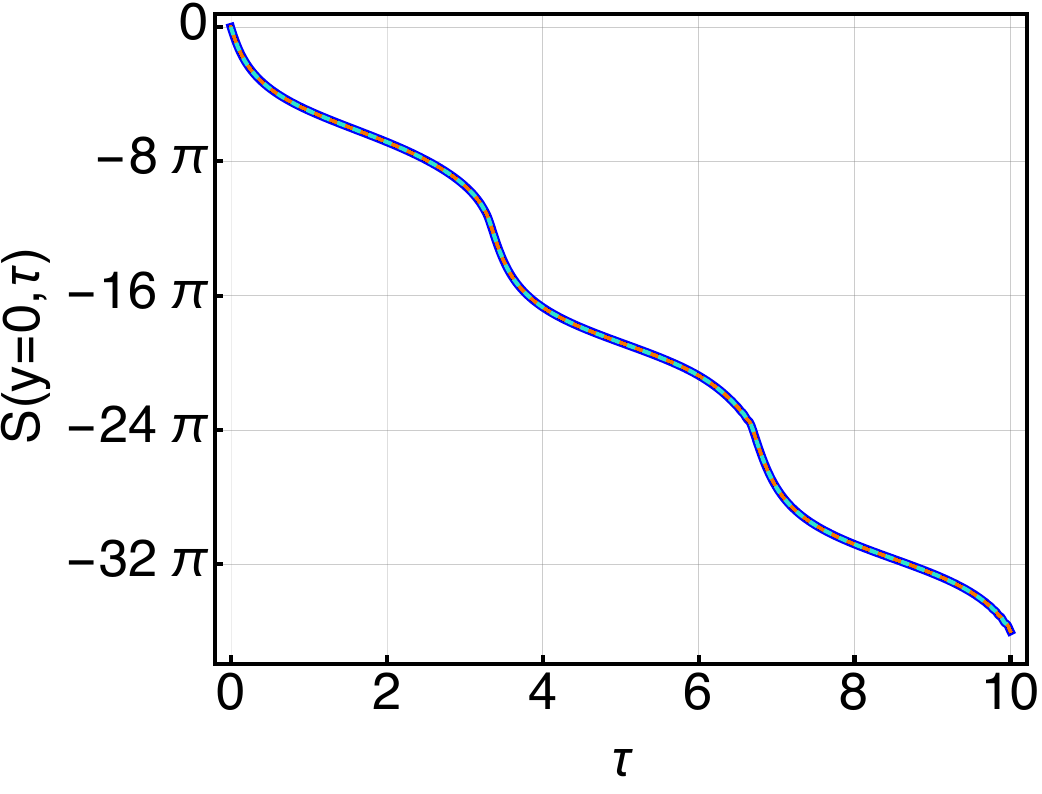}
\caption{\justifying
Time evolution of the condensate phase $S(y=0,\tau)$ for 100 realizations (orange lines) of the noise. We also show the evolution of the stochastic average of $S(y=0,\tau)$ (cyan dashed line), and of the standard density without continuous measurement, $S(y=0,\tau;\lambda=0)$ (blue line).}
\label{fig3}
\end{figure}

\begin{figure}[!t]
\centering
\includegraphics[width=\columnwidth]{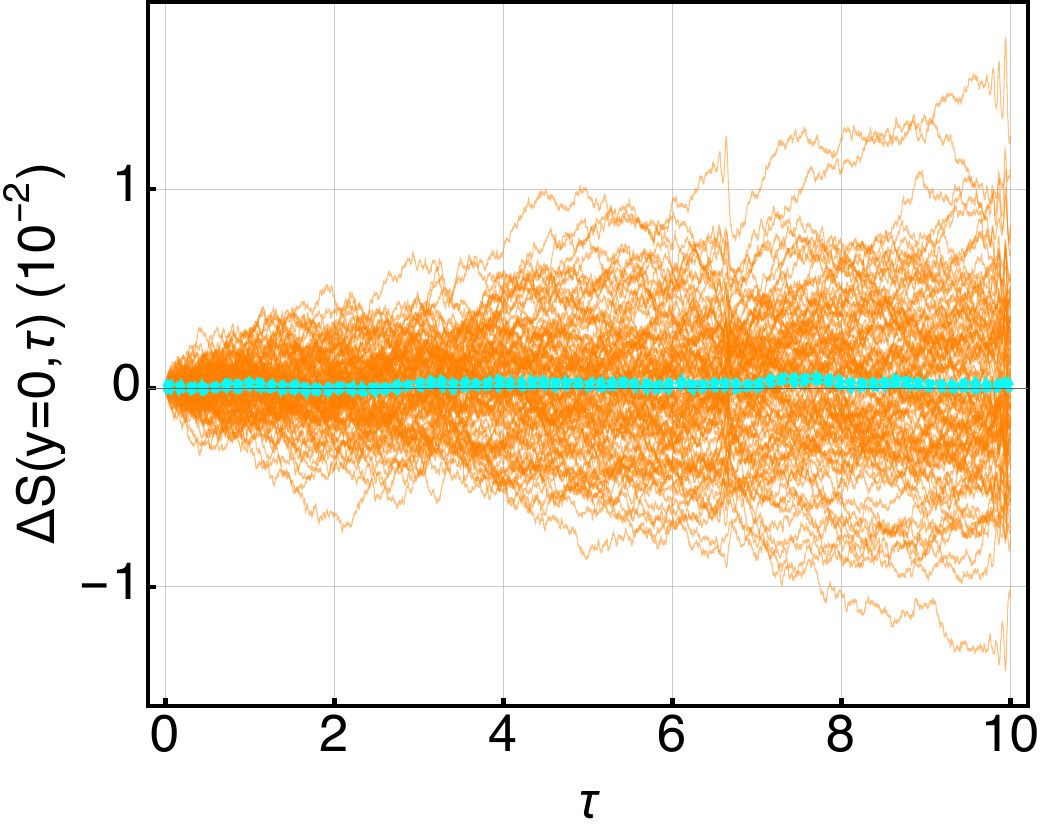}
\caption{\justifying Time evolution of the difference $\Delta S(y=0,\tau)=S(y=0,\tau)-S(y=0,\tau;\lambda=0)$ between the condensate phase $S(y=0,\tau)$ for 100 realizations (orange lines) of the noise, and the standard density without continuous measurement $(\lambda=0)$. The stochastic average of $\Delta S(y=0,\tau)$ is also shown (cyan dashed line).}
\label{fig4}
\end{figure}

We see that, for the parameters chosen, the evolution of each stochastic realization (orange lines), as well as their average (cyan dashed line) fluctuates around that corresponding to the case in which there is no continuous measurement $(\lambda=0)$, and thus standard analogue gravity is recovered (solid blue line). In order to compare in a more evident way the behavior of each realization with respect to the deterministic case ($\lambda=0$), we show in Fig.~\ref{fig2}, the difference $\Delta \tilde{n}(y=0,\tau)$ of the value of $\tilde{n}(y=0,\tau)$ for a given stochastic realization with respect to that of the $\lambda=0$ case. Here, we can explicitly see the smallness of the fluctuations for the realizations, as the differences are at most of order $\mathcal{O}[10^1]$. Moreover, the average of the fluctuations (cyan dashed line) is very close to the deterministic case. For the phase of the wave function condensate ${S}(y,\tau)=\text{Arg}[\tilde{\Psi}(y,\tau)]$, we proceed in the same way as with the density. Thus, in Fig,~\ref{fig3}, we show the evolution of the phase $S(y=0,\tau)$, for the $\lambda=0$ case (solid blue line), the stochastic realizations (orange lines). We also include the evolution of the average of the stochastic realizations (cyan dashed line). We see that the values that ${S}(y=0,\tau)$ takes for each of the realizations are in general very close to the values of the standard case without continuous measurement, so that their difference $\Delta {S}(y=0,\tau)$ is roughly of order $\mathcal{O}(10^{-2})$, as shown in Fig.~\ref{fig4}.
It is natural to ask how do these modifications to the density and the phase of the condensate wave function compare to those of the intrinsic backreaction due to the quantum fluctuations of the bosonic field, which as discussed before are not considered in the derivation of the analogue spacetime metric in this work. We can  obtain an estimate by considering that the leading order correction $\Delta \tilde{n}_\text{Q}$ due to quantum backreaction effects in a number-conserving mean field decomposition of the bosonic field is given by \cite{Schutzhold2005}
\begin{equation}
\Delta \tilde{n}_\text{Q}= x_0^{1/2}\frac{\sqrt{m U_0\tilde{n}_0}}{2 \pi \hbar}, 
\end{equation}
where $\tilde{n}_0$ is the classical dimensionless density which in our case corresponds to the case $\lambda=0$. Although the above expression is valid for the static ($v=0$) Thomas-Fermi solution of the Euler equation for the density distribution, as a first approximation, we can set $\tilde{n}_0$ to be given by the solution of the standard ($\lambda=0$) dimensionless GP equation \eqref{dimlessGPE}. Thus, by considering from Fig.~\ref{fig1} that $\tilde{n}_0 =\mathcal{O}[10^{3}]$, we obtain that $\Delta \tilde{n}_\text{Q}\simeq \mathcal{O}[10^{-1}]$. From Fig.~\ref{fig2}, we see that the stochastic average of $\Delta \tilde{n}$ vanishes, but the same does not hold at the level of each realization. Indeed, for some of them, the corrections to the density reach the value $\Delta \tilde{n}=\mathcal{O}[10^{1}]$. Moreover, we remark that for this particular choice of the operators characterizing the continuous measurement and Markovian feedback [cf. Eq~\eqref{choice}], the fact that the stochastic average of $\Delta \tilde{n}$ vanishes does not automatically imply that there will be not any corrections at the level of the stochastic average to the metric components  in Eq.~\eqref{metric}, as in general there are nontrivial correlations of the density and the phase involved. This applies not only to the example considered here, but for any choices of $\hat{L}$ and $\hat{F}$.

As a final remark, we mention that in addition to the formal equivalence of the CSL model with continuous measurements, the latter have also been considered in the context of BECs to model the interaction between the BEC an a light field, which allows to obtain the density profile of the BEC through homodyne detection of the light after the interaction with the atoms \cite{Szigeti2010}. The aim is the generation of stable spatial modes for an interacting BEC. Given that the observable measured is also the mass density, the correlation and continuous measurement strength considered in Ref.~\cite{Szigeti2010} provide an alternative scenario for testing the corrections to the density and the phase of the wave function condensate.

\section{Conclusions}

We have shown that the effects due to the continuous monitoring and Markovian feedback  of the system can be incorporated in the construction of the Bose-Einstein condensate analogue spacetime metric, for any continuous monitoring and feedback observables defined in terms of the field operators $\hat{\psi}(\x)$ and $\hat{\psi}^\dagger(\x)$. The dynamical evolution of the phase perturbations is given by a generalized Klein-Gordon equation in spacetime, with an analogue metric $g_{\mu \nu}$ which explicitly incorporates the effects of both processes, and which is stochastic.

In the case of a small measurement and feedback strengths satisfying  $\gamma \ll \lambda \ll 1$, we show that with an appropriate unraveling, we can keep the standard analogue-gravity scenario of the phase perturbations satisfying a massless Klein-Gordon equation.  The fact that this result is valid for each realization does not imply that the average phase $\mathbb{E}[S_1]$ and metric $\mathbb{E}[g_{\mu \nu}]$ will also satisfy a massless Klein-Gordon equation. However, we expect that the smallness of the coupling strengths $\gamma$ and $\lambda$ will lead to small deviations with respect to the massless case. A detailed analysis requires the definition of the measurement $\hat{L}$ and feedback operators $\hat{F}$, as well as of the correlation function $D(\x,\y)$ of the noise $\xi_t(\x)$, and goes beyond the scope of our discussion. We leave this analysis for future work, together with the incorporation of quantum backreaction of the quantum fluctuation on the condensate wave function.  

We have provided a concrete example that shows that even for simple choices, the stochasticity due to the measurement considerably increases the difficulty of solving the dynamics. Our example also indicate that we may use the results of this work to design protocols to test some of the more robust collapse models, such as the CSL model. 

Let us remark that although  we focused on analogue gravity in Bose-Einstein condensates, this is not the only system in which a nonlinear Schrödinger equation for the wave function allows the construction of the analogue metric. In this sense, polariton fluids \cite{Jacquet2020} provide an alternative arena to test the effects due to continuous quantum measurements. Moreover, a nonlinear Schrödinger equation for an optical pulse propagating in waveguides or fibers (in the frame co-moving with the pulse) allows to construct an optical analogue spacetime metric, although the analytic signal (which plays the role of the bosonic field in our work) is usually depicted as a classical quantity \cite{Philbin2008}, so there the concept of a continuous quantum measurement (and Markovian feedback) should be reinterpreted accordingly if one incorporates its effects in the dynamical evolution of the evolution.

\section*{Acknowledgments}

The authors thank David Bermudez, Gerard Milburn and the anonimous Referee for useful comments. We also thank Tatiana Iakovleva and our colleagues of the Quantum Machines Unit for useful discussions. This work was supported by JSPS  Program for Forming $\text{Japan’s}$ Peak Research Universities (J-PEAKS) Grant Number JPJS0042023001. We also acknowledge support from OIST. The authors acknowledge the use of ChatGPT (OpenAI, GPT-5.5), to assist in the code generation used in the numerical simulations. The code was carefully examined to confirm its consistency with the intended scope of the simulations.

\begin{appendix}
\section{Gaussian continuous measurement and Markovian Feedback} \label{AppCMFB}
Here we review the basic notions to derive the dynamical evolution of the wave function in Eq.~\eqref{wavefuncmfb}. We follow the approach of Refs.~\cite{Jacobs2006,Jacobs2014} to construct the continuous measurement, and of Ref.~\cite{Tilloy2016} to incorporate the feedback. The derivation for a discrete number of monitored operators can be found in Ref.~\cite{Gaona2021}. We also remark that in Ref.~\cite{Tilloy2016} a mapping from a discrete to a continuous set of observables is provided. Here we discuss directly the continuous case.

For an operator $\hat{L}(\x)$ defined at each point of space $\x$, one can construct through the measurement record $\dd L(\x)$ [cf. Eq.~\eqref{measrec}] the following measurement operator $\hat{A}$ that evolves the system from time $t$ to a time $t+ \dd t$
\cite{Jacobs2014} 
\begin{equation}
\hat{A}=\exp \left[-\frac{\lambda^2}{\dd t} \int \dd \x \dd \y D(\x,\y)L_M(\x)L_M(\y) \right],
\end{equation}
where $L_M(\z)=\dd L(\z)-\hat{L}(\z) \dd t$ ($\z=\x,\y$). As mentioned in the main text, we will derive the corresponding evolution for $\ket{\psi_t}$ in the Itô formalism. Applying $\hat{A}$ to the state $\ket{\psi_t}$ and expanding up to first order in $\dd t$, we have that the non-normalized state $\ket{\widetilde{\psi}_{t+\dd t}}=\hat{A}\ket{\psi_t}$ reads
\begin{equation}
\begin{split}
&\ket{\widetilde{\psi}_{t+\dd t}} =\left(1+ \lambda \int \dd \x \hat{L}(\x) \xi_t(\x) \dd t\right.\\
&\left.-\frac{\lambda^2}{2}\int \dd \x \dd \y D(\x,\y) (\hat{L}(\x)\hat{L}(\y)-4 \ave{\hat{L}(\x)}_t \hat{L}(\y))\dd t \right)\ket{\psi_t},
\end{split}
\end{equation}
with norm
\begin{equation}
\begin{split}
\norm{\widetilde{\psi}_{t+\dd t}}&=1+\frac{3}{2}\lambda^2 \int \dd \x \dd \y D(\x,\y)\ave{\hat{L}(\x)}\ave{\hat{L}(\y)}\dd t \\
&+ \lambda \int \dd \x \ave{\hat{L}(\x)}\xi_t(\x) \dd t.
\end{split}
\end{equation}
Therefore, the normalized state is 
\begin{equation}
\begin{split}
\ket{\psi_{t+\dd t}}&=\frac{\ket{\widetilde{\psi}_{t+\dd t}}}{\norm{{\widetilde{\psi}_{t+\dd t}}}}:=\ket{\psi_t}+\dd \ket{\psi_t}_\text{m},
\end{split}
\end{equation}
where the evolution due to the continuous measurement of $\hat{L}(\x)$ is given by
\begin{equation} \label{cmev}
\begin{split}
\dd \ket{\psi_t}_\text{m} &= \left( -\frac{\lambda^2}{2}\int \dd \x \dd \y D(\x,\y)\hat{L}_N(\x)\hat{L}_N(\y) \dd t \right.\\
&\left.+ \lambda \int \dd \x \hat{L}_N (\x) \xi_t(\x) \dd t \right)\ket{\psi_t}.
\end{split}    
\end{equation}
To incorporate the feedback, it is sufficient to apply the unitary evolution due to $\hat{H}_\text{fb}$ [cf. Eq.~\eqref{fbham}], and expand to first order in $\dd t$. We have 
\begin{equation}
\begin{split}
&e^{-\frac{i}{\hbar}\hat{H}_\text{fb} \dd t}\ket{\psi_{t+\dd t}}:=\ket{\psi_t}+\dd \ket{\psi_t}_\text{m}+ \dd \ket{\psi_t}_\text{fb}+\dd \ket{\psi_t}_{\text{fb}(\text{m})},
\end{split}
\end{equation}
where $\dd \ket{\psi_t}_\text{fb}$ is the evolution due to the feedback, given by
\begin{equation} \label{fbev}
\begin{split}
\dd \ket{\psi}_\text{fb}&=\left(-i\gamma \int \dd \x  \hat{F}(\x) \dd L(\x)\right.\\
&\left.-\frac{\gamma^2}{8 \lambda^2}\int \dd \x \dd \y D^{-1}(\x,\y)\hat{F}(\x)\hat{F}(\y) \dd t \right)\ket{\psi_t},  
\end{split}
\end{equation}
and the Ito term arising from the application of the feedback evolution to the continuous measurement is given by
\begin{equation} \label{Itofbm}
\dd \ket{\psi_t}_{\text{fb(m)}}=\left(-\frac{i \gamma}{2} \int \dd \x \hat{F}(\x)\hat{L}_N (\x) \dd t \right)\ket{\psi_t}.  
\end{equation}
From the results of Eqs.~\eqref{cmev}, \eqref{fbev} and \eqref{Itofbm}, the dynamical evolution of the wave function $\ket{\psi_t}$ due to the continuous measurement of $\hat{L}(\x)$ and Markovian feedback driven by $\hat{F}(\x)$ is 
\begin{equation}
\dd \ket{\psi_t}=\dd \ket{\psi_t}_\text{m}+\dd \ket{\psi_t }_\text{fb}+\dd \ket{\psi_t}_{\text{fb(m)}},
\end{equation}
which is Eq.~\eqref{wavefuncmfb} of the main text. 

\section{1D reduction of the CSL model} \label{CSLapp}

The Continuous Spontaneous Localization (CSL) model considers the following dynamical evolution (in the Itô formalism) for the wave function $\ket{\psi_t}$ of the system \cite{Bassi2013}
\begin{equation} \label{CSL}
\begin{split}
\dd \ket{\psi_t}&=\left(-\frac{i}{\hbar}\hat{H}\dd t + \frac{\sqrt{\gamma}}{m_0}\int \dd \x \hat{M}_N(\x)\xi_t(\x)\dd t\right.\\
&\left.-\frac{\gamma}{2m_0^2}\int \dd \x \dd \y G(\x,\y)\hat{M}_N (\x)\hat{M}_N(\y)\right)\ket{\psi_t}, 
\end{split}
\end{equation}
with $\gamma$ a coupling constant, $m_0$ a reference mass, which is taken to be that of a nucleon, and $\hat{M}_N(\x)=\hat{M}(\x)-\ave{\hat{M}(\x)}$, with $\hat{M}(\x)$ the mass density operator, which in our case is 
\begin{equation}
\hat{M}(\x)=m \hat{N}(\x)=m \hat{\psi}^\dagger(\x) \hat{\psi}(\x).
\end{equation}
The noise $\xi_t(\x)$ satisfies
\begin{equation}
\mathbb{E}[\xi_t(\x)\xi_{t'}(\y)]=G(\x,\y)\delta(t-t'),
\end{equation}
with
\begin{equation}
G(\x,\y)=\frac{1}{(4 \pi r_c^2)^{3/2}}e^{-(\x-\y)^2/(4 r_c^2)}.    
\end{equation}
Thus, in the CSL model of Eq.~\eqref{CSL}, the standard Schrödinger evolution driven by the Hamiltonian $\hat{H}$ is modified by the addition of nonlinear and stochastic terms. As can be seen from Eq.~\eqref{cmev}, the CSL model is formally equivalent to a continuous measurement of the mass density with continuous measurement strength $\lambda=\sqrt{\gamma}/m_0$. It is more usual to find in the CSL literature, instead of $\gamma$, a collapse rate $\lambda_\text{CLS}$, given by 
\begin{equation}
\lambda_\text{CSL}=\frac{\gamma}{(4 \pi r_c^2)^{3/2}}.  
\end{equation}
Instead of working with Eq.~\eqref{CSL}, we consider the following linearized unraveling
\begin{equation} \label{CSLlin}
\begin{split}
\dd \ket{\psi_t}&=\left(-\frac{i}{\hbar}\hat{H}\dd t + \lambda \int \dd \x \hat{M}(\x)\xi_t(\x)\dd t \right.\\
&\left.-\frac{\lambda^2
}{2}\int \dd \x \dd \y G(\x,\y)\hat{M}(\x)\hat{M}(\y)\dd t \right)\ket{\psi_t}.  
\end{split}
\end{equation}
We will consider our BEC to be tightly confined, and without loss of generality, we set 
\begin{equation}
\hat{\psi}(\x) \simeq \hat{\psi}(x)\phi(y,z),    
\end{equation}
where $\hat{\psi}(x)$ such that the number density $\hat{\psi}^\dagger(x)\hat{\psi}(x)$ is normalized to the total number of atoms of the BEC, and therefore this requires $\phi(y,z)$ to be  normalized to the unity. For a cylindrically symmetric harmonic trap, we consider 
\begin{equation}
\phi(y,z)=\frac{1}{\sqrt{\pi}a_\perp}\exp\left[-\frac{y^2+z^2}{2 a_\perp^2} \right], \qquad a_\perp=\sqrt{\frac{\hbar}{m \omega_\perp}}, 
\end{equation}
with $a_\perp$ the oscillation length in the transverse direction, defined in terms of the corresponding   trapping frequency $\omega_\perp$. Let us consider the stochastic term in Eq.~\eqref{CSLlin}. We have that
\begin{equation}
\int \dd \x \hat{M}(\x)\overline{\xi}_t(\x)\dd t = m \int \dd x \hat{\psi}^\dagger(x)\hat{\psi}(x) \xi_t(x)\dd t,  
\end{equation}
where we are defining the noise $\xi_t(x)$ as
\begin{equation}
\xi_t(x)=\int \dd y \dd z |\phi(y,z)|^2 \xi_t(\x).
\end{equation}
Thus, $\xi_t(x)$ satisfies
\begin{equation}
\mathbb{E}[\xi_t(x)]=0, \quad \mathbb{E}[\xi_t(x)\xi_{t'}(x')]=D(x,x')\delta(t-t'),   
\end{equation}
with 
\begin{equation}
D(x,x')=\int \dd y \dd z \dd y' \dd z'|\phi(y,z)|^2|\phi(y',z')|^2 G(\x,\x').    
\end{equation}
Straightforward calculations show that
\begin{equation}
D(x,x')=\frac{1}{4 \pi^{3/2}r_c(a_\perp^2 + 2 r_c^2)}\exp \left(-\frac{(x-x')^2}{4 r_c^2} \right).
\end{equation}
Setting $\hat{L}(x)=m \hat{\psi}^\dagger(x)\hat{\psi}(x)$, we have that the CSL dynamical evolution in Eq.~\eqref{CSLlin} can be recast as 
\begin{equation}
\begin{split}
\dd \ket{\psi_t}&=\left(-\frac{i}{\hbar}\hat{H}\dd t + \lambda \int \dd x \hat{L}(x)\xi_t(x)\dd t \right.\\
&\left.- \frac{\lambda^2}{2}\int \dd x \dd x'D(x,x')\hat{L}(x)\hat{L}(x') \dd t \right)\ket{\psi_t},
\end{split}
\end{equation}
thus obtaining an effective one-dimensional dynamical evolution for the wave function of the system.

\end{appendix}

\bibliography{references}
\end{document}